\documentclass[11pt]{article}

\usepackage[dvips]{graphicx}
\usepackage{epsfig,mathtools,amsmath,amssymb,verbatim,mathrsfs,array,layout,textcomp,latexsym, slashed,graphicx,bbm,physics,tensor,cite,caption,bbm}

\usepackage[normalem]{ulem}
\usepackage{appendix}
\usepackage{enumitem}
\usepackage{rotating}
\usepackage[hidelinks]{hyperref}
\usepackage[usenames,dvipsnames]{xcolor} 

\usepackage{soul}
\usepackage{dsfont}

\allowdisplaybreaks

\makeatletter

\newenvironment{bottompar}{\par\vspace*{\fill}}{\clearpage}
\newcommand*{\xdash}[1][3em]{\rule[0.5ex]{#1}{0.55pt}}
\def\mysection#1{{\bf #1.} }

\def\mysection#1{{\bf #1.}}

\newcommand\mydots{\hbox to 1.1em{$\,\cdot\hss\cdot\hss\cdot\,$}}

\begin{document}
	
	\begin{titlepage}
		\setcounter{page}{1} \baselineskip=15.5pt 
		\thispagestyle{empty}
		$\quad$
		\vskip 60 pt
		
		\begin{center}
			{\fontsize{18}{18} \bf Is inflation thermal?}
		\end{center}
		
		\vskip 20pt
		\begin{center}
			\noindent
			{\fontsize{13}{30}\selectfont Paolo Creminelli$^{1,2,3}$, Jes\'us Gamb\'in Egea$^{1,2}$, and Flavio Riccardi$^{4,5}$}
		\end{center}
		
		\begin{center}
			\vskip 4pt
			\textit{ $^1${ICTP, International Centre for Theoretical Physics, Strada Costiera 11, 34151, Trieste, Italy}
			}
            \vskip 5pt
            \textit{ $^2${IFPU - Institute for Fundamental Physics of the Universe, Via Beirut 2, 34014, Trieste, Italy}
			}
            \vskip 5pt
            \textit{ $^3${INFN, Sezione di Trieste, Via Valerio 2, 34127 Trieste, Italy}
			}
			\vskip 5pt
			\textit{ $^{4}${Dipartimento di Fisica, Sapienza Università di Roma, Piazzale Aldo Moro 5, 00185, Roma, Italy}
			}
			\vskip 5pt
			\textit{ $^{5}${INFN, Sezione di Roma, Piazzale Aldo Moro 5, 00185, Roma, Italy}
			}
		\end{center}
		
		\vspace{0.4cm}
		\centerline{\bf Abstract}
		\vspace{0.3cm}
		\noindent 

Do inflationary perturbations inherit the Gibbons--Hawking thermality of de Sitter space? The inflaton background selects a preferred foliation and breaks the de Sitter boosts. If deviations from the de Sitter geometry and from scale invariance are neglected, the remaining symmetries still make the state stationary along a comoving worldline. We show that this stationary state is in general not thermal: correlation functions along the worldline violate the Kubo--Martin--Schwinger (KMS) condition. This happens even though the Bunch--Davies state can still be defined by analytic continuation from the sphere.  We exhibit the violation explicitly in several examples. In particular, models with a reduced speed of sound satisfy the KMS condition at the level of the tree-level two-point function but violate it in the three-point function.

		\begin{bottompar}
			\noindent\xdash[15em]\\
			\small{
				creminel@ictp.it\\
				jgambin@ictp.it\\
				flavio.riccardi@uniroma1.it}
		\end{bottompar}
	\end{titlepage}
	
	\setcounter{page}{2}
	\newpage
	
	\tableofcontents

\section{Introduction} \label{sec: Intro}
De Sitter spacetime possesses a characteristic Gibbons--Hawking temperature associated with its cosmological horizon \cite{Gibbons:1977mu},
\begin{equation}
T_{\rm dS}=\frac{H}{2\pi} \,.
\end{equation}
Geometrically, this thermal property arises from the regularity of the Euclidean continuation to the sphere $S^d$, which fixes the imaginary-time periodicity \cite{Figari:1975km}. The Bunch--Davies vacuum is thermal when restricted to a static patch, so an Unruh--DeWitt detector carried by a geodesic observer measures this temperature \cite{Unruh:1976db,DeWitt:1980hx,Birrell:1982ix}.\footnote{Static observers away from the origin are accelerated and measure a locally blueshifted temperature \cite{Deser:1997ri}.} In the Poincar\'e patch,
\begin{equation}
\dd s^2=-\dd t^2+a^2(t)\dd \mathbf{x}^{\, 2} \,, \quad a(t)=e^{Ht} \,,
\end{equation}
an observer at fixed $\mathbf{x}$ follows a geodesic parametrized by proper time $t$. Comoving observers measure the temperature $T_{\rm dS}$, since their worldline is equivalent to the one at the origin of the static patch.

During slow-roll inflation, the metric is not exactly de Sitter. The Hubble parameter becomes slowly time-dependent and, correspondingly, a comoving observer sees a slowly changing temperature $H(t)/(2\pi)$. But during inflation one has to take into account a more important deviation from the pure de Sitter case.
The time dependence of the inflaton background selects a preferred spatial foliation, so the perturbations need not respect the full de Sitter symmetry group, even when the background metric is approximated by de Sitter. The spontaneous breaking of the de Sitter isometries allows a modified speed of sound of inflaton perturbations and higher spatial derivative operators consistent with this reduced symmetry \cite{Cheung:2007st}. In this work we investigate whether the thermality of de Sitter survives when the perturbation dynamics includes operators that break de Sitter invariance. We assume that the dilation isometry ($t \to t +c \,, \; \vec x \to \vec x e^{-Hc}$) is (approximately) preserved, motivated by the observed (quasi)-scale invariance of the scalar spectrum. In the following we will neglect deviations from scale invariance and we will take the geometry to be exact de Sitter.

The dilation isometry acts as a time-translation for a comoving observer. The dynamics of a comoving observer is therefore stationary and the question is whether it is thermal or not. One might expect that thermality is preserved, since the Euclidean continuation of the solution is still a sphere with imaginary-time period $2\pi/H$ and this continuation still selects the correct vacuum state (see for instance \cite{Maldacena:2024uhs}). Yet thermality requires the correlation functions to satisfy the Kubo--Martin--Schwinger (KMS) condition \cite{Kubo:1957mj, Martin:1959jp}, which combines imaginary-time periodicity with analyticity in a region of complex $t$. As we will see, the geometrical periodicity of the sphere alone does not ensure the required analyticity when the dynamics depends on the preferred foliation: {\em inflation is in general not thermal}.

The departure from thermality during inflation has been investigated in models with explicit UV breaking of Lorentz invariance, which induces a dispersion of the inflaton modes \cite{Busch:2012ne}.  Our setup is physically different: Lorentz invariance is preserved and the breaking of thermality is due to the time-evolution of the inflaton. Despite the different setup,  our calculations of the two-point function are a straightforward generalisation of the ones in \cite{Busch:2012ne}.

The paper is organized as follows. In Secs.~\ref{sec: KMS} and \ref{sec: KMS dS}, we briefly review the KMS condition and its realization for a scalar field in exact de Sitter spacetime. In Sec.~\ref{sec: KMS inflation}, we study the KMS property in the presence of the preferred foliation selected by the inflaton background. We examine how spatial derivative operators that preserve scale invariance but break de Sitter invariance affect the response of a comoving detector. 
For a free field with a single spatial kinetic term containing $2n$ derivatives, the two-point function satisfies KMS at $T_n=nT_{\rm dS}$, which differs from the Gibbons--Hawking temperature for $n>1$. When spatial kinetic terms of different orders are present, the two-point function generically violates KMS and admits no thermal interpretation. Free models with reduced sound speed, $c_s<1$, satisfy KMS at the Gibbons--Hawking temperature $T_{\rm dS}$. KMS is however broken at the level of interactions: the operator that reduces $c_s$ also generates interactions that violate KMS in the three-point function, as we show in App.~\ref{app: 3-point}.
We conclude in Sec.~\ref{sec: Discussion}.

\section{KMS condition and fluctuation-dissipation theorem} \label{sec: KMS}

Thermal equilibrium at temperature $T\equiv\beta^{-1}$ is characterized by the KMS condition with respect to the time evolution generated by the Hamiltonian $H$. For two operators $A$ and $B$, define the Wightman correlators $G_-(t)\equiv\expval{A(t)B(0)}$ and $G_+(t)\equiv\expval{B(0)A(t)}$, where we have used time-translation invariance to set the time argument of $B$ to zero. For a Gibbs density matrix $\rho=e^{-\beta H}/Z$, with $Z=\tr e^{-\beta H}$ and $A(z)=e^{iHz}A(0)e^{-iHz}$, the spectral representation of the Wightman correlator reads
\begin{equation}
	G_-(z)=\frac{1}{Z}\sum_{n,m}e^{-\beta E_n+iz(E_n-E_m)}A_{nm}B_{mn}\,,
\end{equation}
where $A_{nm}$ and $B_{mn}$ are energy-basis matrix elements. If they grow at most polynomially in $E_n$ and $E_m$, the thermal weights ensure analyticity in $-\beta<\Im z<0$, while reversing the operator order gives $G_+$ analytic in $0<\Im z<\beta$. Trace cyclicity then yields
\begin{equation}
	G_-(z)=\frac{1}{Z}\tr\!\left[e^{-\beta H}A(z)B(0)\right] =\frac{1}{Z}\tr\!\left[A(z+i\beta)e^{-\beta H}B(0)\right] =G_+(z+i\beta)\,, \quad\Im z\in (-\beta,0)\, .
\end{equation}
For $A=B$, this becomes $G_-(z)=G_-(-z-i\beta)$, a reflection about $z=-i\beta/2$. These analytic relations define the KMS condition even when a global Gibbs density matrix is unavailable \cite{Haag:1967sg}.

Equivalently, combining the two orderings of the Wightman correlator,
\begin{equation}
\label{eq:KMS}
\mathcal{G}(z)=
\begin{cases}
G_-(z)\,, & -\beta<\Im z<0\,,\\
G_+(z)\,, & 0<\Im z<\beta\,,
\end{cases}
\end{equation}
the KMS condition reads
\begin{equation}
	\mathcal{G}(z+i\beta)=\mathcal{G}(z) \,.
\end{equation}
The periodicity holds for $z$ in the lower strip and defines a periodic extension of $\mathcal{G}(z)$. We emphasize that analyticity throughout the open strips is essential, since imaginary-time periodicity alone does not guarantee thermality. The two real-time Wightman orderings are recovered as boundary values approached from within their respective strips, with the corresponding $i\epsilon$ prescriptions: $G_\pm(\Delta t)=\lim_{\epsilon\to0^+}\mathcal{G}(\Delta t\pm i\epsilon)$.

For the autocorrelation of an observable $A=B$, stationarity implies $G_+(t)=G_-(-t)$. With the Fourier convention $\widetilde{G}_-(\omega)=\int_{\mathbb R} \frac{\dd t}{\sqrt{2\pi}}\,e^{i\omega t}G_-(t)$, the KMS condition in frequency space is
\begin{align} \label{eq: KMS frec}
\widetilde{G}_-(\omega) =e^{\beta\omega}\widetilde{G}_-(-\omega)\,, \quad
r(\omega)\equiv\frac{1}{\omega} \log\frac{\widetilde{G}_-(\omega)} {\widetilde{G}_-(-\omega)}=\beta \,,
\end{align}
where we used analyticity in the strip $\Im z \in(-\beta,0)$. In what follows, we will use $r(\omega)$ to test the KMS condition, since any frequency dependence of this function rules it out.

The KMS condition in frequency space is closely related to the response of a weakly coupled detector \cite{Unruh:1976db,DeWitt:1980hx}. Consider a detector with energy levels $E_i$, coupled to the observable $A$ through $H_{\rm int}(t)=g\,m(t)A(t)$, where $m(t)$ is an operator acting on the Hilbert space of the detector. At leading order in $g$, the transition rate $i\to j$ in the long-time limit after detector switch-on is (see for example \cite{Birrell:1982ix})
\begin{align} \label{eq:detectorrate}
\dot{\mathbb{P}}_{ij} = g^2 \abs{m_{ji}}^2 \int_{\mathbb R} \dd \Delta t \, e^{i(E_i-E_j) \Delta t} G_-(\Delta t)= \sqrt{2\pi} \, g^2 \abs{m_{ji}}^2 \widetilde{G}_-(E_i-E_j) \,,
\end{align}
where $m_{ji}= \bra{E_j} m(0) \ket{E_i}$. Equation~(\ref{eq: KMS frec}) and the Hermiticity of $m$ then imply detailed balance,
\begin{equation} \label{eq:balance}
e^{-\beta E_i}\dot{\mathbb{P}}_{ij} = e^{-\beta E_j}\dot{\mathbb{P}}_{ji} \,.
\end{equation}
This relation identifies $T=\beta^{-1}$ as the temperature probed by the detector.

Another important physical consequence of the KMS condition is the {\it fluctuation--dissipation} theorem \cite{Callen:1951vq,Kubo:1966fyg}. Defining the retarded response $\chi(t) = i \theta(t) \langle[A(t),A(0)] \rangle$, one obtains
\begin{equation}
	\label{eq:FDT}
	\frac{\widetilde{G}_-(\omega)+\widetilde{G}_-(-\omega)}{2} = \coth\!\left(\frac{\beta\omega}{2}\right) \Im \widetilde{\chi}(\omega) \,,
\end{equation}
which relates the symmetric fluctuations to the dissipative part of the response.

\section{KMS in de Sitter} \label{sec: KMS dS}

Consider a free massive scalar field on $d$-dimensional de Sitter spacetime in the Bunch--Davies (Euclidean) vacuum. Along a timelike geodesic, the complex-time two-point function takes the well-known form \cite{Bunch:1978yq}
\begin{equation} \label{eq:2pointdS}
\mathcal{G}(z) = \frac{H^{d-2} \, \Gamma\left(\frac{d-1}{2}+i\nu\right) \Gamma\left(\frac{d-1}{2}-i\nu\right)}{(4\pi)^{d/2} \, \Gamma\left(\frac{d}{2}\right) }{}_2F_1\left(\frac{d-1}{2} +i\nu,\frac{d-1}{2} -i\nu; \frac{d}{2}; \frac{1+\cosh(Hz)}{2} \right) \,, 
\end{equation}
where $z$ is the complexified proper-time separation, and $\nu^2=m^2/H^2-(d-1)^2/4$.

\begin{figure}[t]
\centering
\begin{minipage}[c]{0.45\textwidth}
    \centering
    \includegraphics[width=\linewidth]{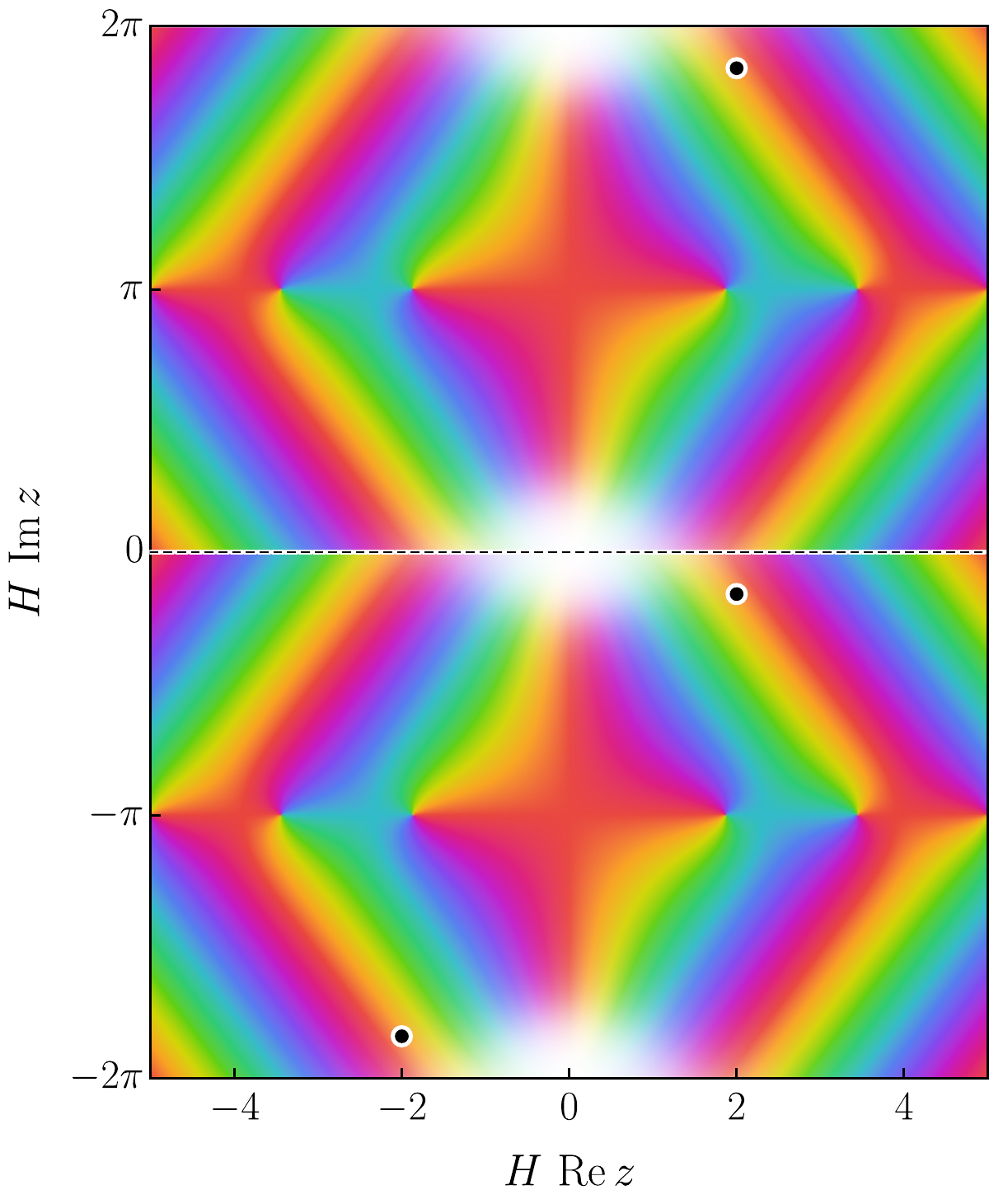}
\end{minipage}\hfill
\begin{minipage}[c]{0.5\textwidth}
	\caption{Complex-time correlator $\mathcal{G}(z)$ in four spacetime dimensions for $\nu=2$. Color and brightness encode its phase and magnitude, respectively. The black dashed line marks the cut between the analytic strips. The marked points illustrate the KMS relation $\mathcal{G}(z) = \mathcal{G}(-z-i\beta_{\rm dS}) = \mathcal{G}(z+i\beta_{\rm dS})$. The two points below the cut are related by reflection about $-i\beta_{\rm dS}/2$.}
    \label{fig:analytic}
\end{minipage}
\end{figure}

The principal branch of the hypergeometric function ${}_2F_1(a,b;c,w)$ is defined with a cut along real $w\geq1$. For $w=(1+\cosh(Hz))/2$, this cut corresponds to the horizontal lines $\Im z=n\beta_{\rm dS}$, where $\beta_{\rm dS} \equiv 2\pi/H$ and $n\in\mathbb Z$. Hence, $\mathcal{G}$ is analytic throughout the open thermal strip $-\beta_{\rm dS}<\Im z<0$. 
The $i\beta_{\rm dS}$-periodicity of $\mathcal{G}$ establishes the KMS property at the Gibbons--Hawking temperature $T_{\rm dS}$. Figure~\ref{fig:analytic} illustrates this analytic structure.

This thermality extends to local de Sitter-invariant interacting theories in the corresponding interacting Bunch--Davies state, under the standard positivity and analyticity assumptions \cite{Bros:1998ik}. For the two-point function, the result can be understood through the de Sitter K\"all\'en--Lehmann representation \cite{Bros:1995js,Hogervorst:2021uvp,DiPietro:2021sjt,Loparco:2023rug}, schematically
\begin{equation}
\label{eq:KallenLehman}
\mathcal{G}_{\rm int}(z) = \int_{0}^\infty \dd \mu(m^2)\, \mathcal{G}_{\rm free}(z;m^2) \,,
\end{equation}
where $m^2$ is the mass squared of the free spectral kernels and $\dd\mu(m^2)$ is a positive spectral measure. All free kernels satisfy KMS at the same temperature: the interactions modify their spectral weights while preserving the thermal relation. For instance, it is easy to check that the correlators of a generic CFT on de Sitter space \cite{Green:2013rd} satisfy the KMS condition.

\section{KMS in inflation}
\label{sec: KMS inflation}

We consider scalar fluctuations with modified quadratic dynamics on the de Sitter background $a(t)=e^{Ht}$, with constant $H$. In each model, the state is selected by requiring positive-frequency adiabatic behavior in the asymptotic past.\footnote{As shown in Sec.~\ref{sec: Euc quantization}, the same state is obtained by quantizing on the Euclidean sphere imposing regularity at the pole for the scenarios considered here.} We evaluate the two-point function along a comoving worldline, where the proper time coincides with $t$.

We first consider the simplest modification, introducing a constant sound speed:
\begin{equation} \label{eq:actioncs}
S=\frac{1}{2}\int_{\mathbb R^d} \dd^d x \, a^{d-1} \left( \dot{\phi}^2-c_s^2a^{-2} \abs{\nabla\phi}^2-m^2\phi^2 \right) \,.
\end{equation}
For $c_s>0$, rescaling $\mathbf{x}=c_s\mathbf{y}$ gives the $c_s=1$ action up to a factor $c_s^{d-1}$. Absorbing this factor into the field normalization yields the comoving Wightman function
\begin{equation} \label{eq:cscorrelator}
G_-(\Delta t) = c_s^{1-d} \left( G_-(\Delta t)\big|_{c_s=1}\right) \,.
\end{equation}
The factor $c_s^{1-d}$ cancels from the ratio in Eq.~(\ref{eq: KMS frec}), so the two-point function satisfies the KMS condition at $\beta_{\rm dS}$. 
In the EFT of inflation, the operator that reduces $c_s$ also generates cubic and quartic interactions, including a contribution of the form $\dot\phi^3$ \cite{Cheung:2007st}. App.~\ref{app: 3-point} shows that the leading connected three-point function for this vertex violates KMS.

We now move to study models in which higher-order spatial kinetic terms are important. 
It is worth stressing that this possibility actually occurs in simple UV-complete models as a consequence of the spontaneous breaking of Lorentz invariance.
The simplest example, see e.g.~\cite{Creminelli:2023kze, Hui:2023pxc, Creminelli:2026bgb}, is the theory of a complex scalar whose phase is linearly evolving in time (finite chemical potential): the Goldstone mode has a dispersion relation of the form $\omega^2 \simeq c_s^2 k^2 + k^4/\Delta^2$,  for $c_s \ll 1$. This describes a non-relativistic superfluid \cite{Esposito:2026diu}, with the so-called Bogoliubov spectrum. The inflationary phenomenology of this class of models has been studied for instance in \cite{Assassi:2013gxa}.

We first consider a model with a pure higher-power dispersion relation:
\begin{equation} \label{eq:actionk2n}
S = \frac{1}{2} \int_{\mathbb R^d} \dd^d x \, a^{d-1} \left[ \dot{\phi}^2 -c^2a^{-2n}H^{2(1-n)} \phi(-\nabla^2)^n\phi -m^2\phi^2 \right] \,,
\end{equation}
where $c>0$, $n$ is a positive integer, and $\nabla^2=\partial_i\partial_i$. The case $n=1$ reproduces the sound-speed modification, while $n=2$ gives the quartic spatial operator relevant to ghost inflation \cite{Arkani-Hamed:2003juy}. Using the canonically normalized field $\varphi=a^{(d-1)/2}\phi$ and $\nu^2=m^2/H^2-(d-1)^2/4$, the modes obey
\begin{equation} \label{eq:k2nEOM}
\ddot{\varphi}_k+ H^2\left[ c^2\left(\frac{k}{aH}\right)^{2n}+\nu^2 \right]\varphi_k=0 \,,
\end{equation}
with normalized positive-frequency solution
\begin{equation}
\label{eq:k2nmodes}
\varphi_k(t)= \sqrt{\frac{\pi}{4Hn}}\, e^{-\pi\nu/(2n)} H^{(1)}_{i\nu/n}\! \left[ \frac{c}{n}\left(\frac{k}{a(t)H}\right)^n \right] \,,
\end{equation}
where $H^{(1,2)}$ are Hankel functions.
Introducing $\kappa=k/[H\sqrt{a(t_x)a(t_y)}]$, the equal-position correlator becomes
\begin{align} \label{eq:k2nintegral}
\nonumber
G_-(\Delta t) = & \frac{\pi H^{d-2}} {2n(4\pi)^{(d-1)/2}\Gamma((d-1)/2)} \int_0^\infty \dd \kappa\,\kappa^{d-2} \\
&\times H^{(1)}_{i\nu/n}\! \left(\frac{c}{n}\kappa^n e^{-\frac{nH}{2}(\Delta t-i\epsilon)}\right) H^{(2)}_{i\nu/n}\! \left(\frac{c}{n}\kappa^n e^{\frac{nH}{2}(\Delta t-i\epsilon)}\right) \,.
\end{align}
Up to a $z$-independent normalization, the analytic continuation of the correlator is
\begin{equation} \label{eq:k2ncorrelator}
\mathcal{G}(z)\propto {}_2F_1\!\left( \frac{d-1}{2n}+\frac{i\nu}{n}, \frac{d-1}{2n}-\frac{i\nu}{n}; \frac{d-1}{2n}+\frac{1}{2}; \frac{1+\cosh(nHz)}{2} \right) \,.
\end{equation}
For the fields considered here, this function is analytic in $-\beta_n<\operatorname{Im}z<0$ and periodic under $z\to z+i\beta_n$, with $\beta_n \equiv 2\pi/(nH)=\beta_{\rm dS}/n$. 
Although the two-point function satisfies the KMS condition at $T_n=n\,T_{\rm dS}$, this temperature differs from the de Sitter temperature for $n>1$.
The same temperature was found in the high-frequency response of a geodesic detector in studies of ultraviolet Lorentz violation \cite{Busch:2012ne}. For the pure-power dispersion considered here, the KMS relation holds exactly at all detector frequencies $\omega$.

Finally, we consider a model of inflationary perturbations that combines quadratic and quartic spatial operators:
\begin{equation} \label{eq:actionmixed}
S=\frac{1}{2}\int_{\mathbb R^d} \dd^d x \, a^{d-1} \left[ \dot{\phi}^2 -c_s^2a^{-2} \abs{\nabla\phi}^2 -\frac{4\alpha^2}{H^2}a^{-4}(\nabla^2\phi)^2 -m^2\phi^2 \right] \,.
\end{equation}
Throughout this section, we take Lorentz invariance to be a fundamental symmetry broken only spontaneously by the inflaton background, an assumption that distinguishes our setup from that of Ref.~\cite{Busch:2012ne}.
In particular, microcausality (the commutativity of operators at spacelike separation) will hold on any background.
Microcausality implies $c_s \le 1$ and $ \alpha \lesssim 1$ if we want the theory to make sense at energies of order $H$, see \cite{Creminelli:2026bgb, Pajer:2026qtt} for more detailed bounds.

The canonical modes of the mixed model obey
\begin{equation} 	\label{eq:mixedEOM}
	\ddot{\varphi}_k+ \left[ c_s^2\left(\frac{k}{a}\right)^2 +\frac{4\alpha^2}{H^2}\left(\frac{k}{a}\right)^4 +H^2\nu^2 \right]\varphi_k=0 \,.
\end{equation}
For $\alpha>0$, the normalized positive-frequency solution can be written in closed form \cite{Bartolo:2010bj}:
\begin{equation} \label{eq:chiFtheory}
		\varphi_k(t) =\chi\left(\frac{k}{a(t)H}\right) , \,\,\, \chi(u) = \frac{1}{\sqrt{2H}}\, e^{i\alpha u^2-\frac{\pi}{4} \left(\nu+\frac{c_s^2}{4\alpha}\right)} \left(\sqrt{2\alpha}\,u\right)^{-i\nu} U\!\left( \frac{1-i\nu}{2}-\frac{ic_s^2}{8\alpha}, 1-i\nu,-2i\alpha u^2 \right) ,
\end{equation}
where $U$ is the confluent hypergeometric function. The detector response for this dispersion relation was also studied in the context of ultraviolet Lorentz violation \cite{Busch:2012ne}.

\begin{figure}[t]
    \centering
    \includegraphics[width=0.6\linewidth]{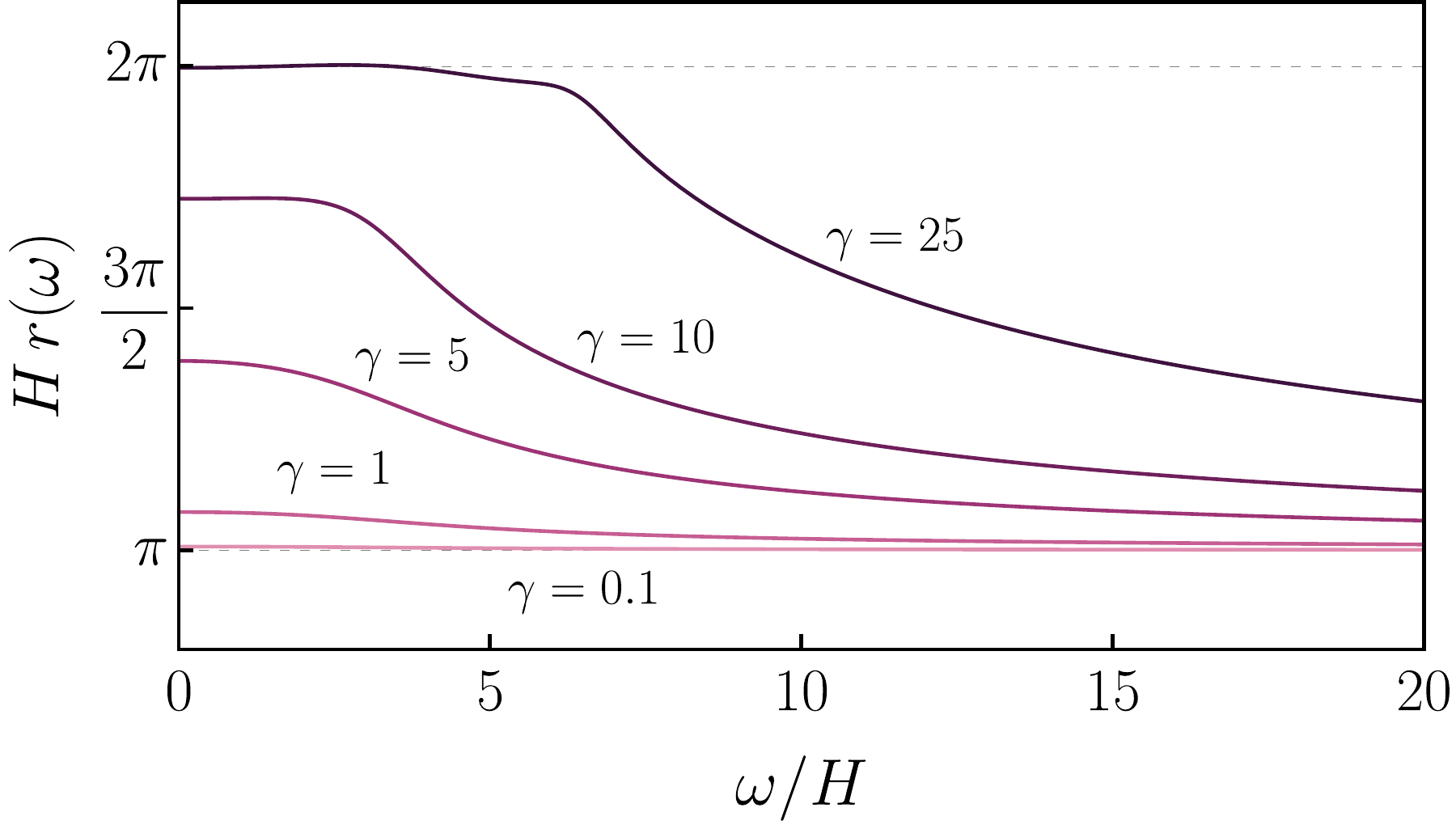}
	\caption{$H \, r(\omega)$, defined in Eq.~(\ref{eq:ratio}), as a function of $\omega/H$ for $\nu=2$ in four spacetime dimensions. From light to dark, the curves correspond to $\gamma=c_s^2/\alpha=\{0.1,1,5,10,25\}$. The horizontal dashed lines mark $\pi$, the high-frequency limit, and $2\pi$, the value corresponding to the de Sitter temperature $T_{\rm dS}$.}
    \label{fig:rvsomega}
\end{figure}

The frequency-space correlator follows directly from the mode functions,\footnote{In the momentum integral for $G_-(t_x-t_y)$, setting $\kappa=k/[H\sqrt{a(t_x)a(t_y)}]$ makes stationarity explicit. Fourier transforming in $t\equiv t_x-t_y$ and changing to $u=\kappa e^{-Ht/2}$ and $v=\kappa e^{Ht/2}$ then gives two complex-conjugate integrals.}$^,$\footnote{To obtain a sufficient condition for KMS, assume that $\chi$ is holomorphic in the upper half-plane and that the contour in Eq.~(\ref{eq: G in frec}) can be rotated through $\pi$ without the endpoint contributions. If $\chi(-u+i0)=e^{i\vartheta}\chi^*(u)$ for $u>0$, with constant $\vartheta\in\mathbb{R}$, the rotation introduces a factor of modulus $e^{\pi\omega/H}$, giving $\widetilde G_-(\omega)=e^{2\pi\omega/H}\widetilde G_-(-\omega)$ and $r(\omega)=2\pi/H$. The standard modes in de Sitter satisfy this criterion, whereas the mixed modes studied here do not. \label{foot: sufficient condition}}
\begin{equation} \label{eq: G in frec}
	\widetilde G_-(\omega) = \frac{2H^{d-2}}{\sqrt{2\pi}(4\pi)^{(d-1)/2} \Gamma((d-1)/2)} \abs{\int_0^{\infty(1+ i \epsilon)} \dd u\,u^{(d-3)/2-i\omega/H} \chi(u)}^2 \,.
\end{equation}
Substituting Eq.~(\ref{eq:chiFtheory}), we can evaluate the integral analytically.\footnote{The integral defining $\widetilde G_-(\omega)$ is infrared divergent in the massless case $m=0$, for which $\nu=i(d-1)/2$. We restrict the following results to the region of parameter space where the integral converges.} In terms of the parameters
\begin{equation}
	\gamma\equiv\frac{c_s^2}{\alpha}\,,\quad
	a_\pm\equiv\frac{d-1}{4}-\frac{i}{2}\left(\frac{\omega}{H}\pm\nu\right)\,, \quad
	c_\pm\equiv\frac{d+1}{4}-\frac{i\omega}{2H}\pm\frac{i\gamma}{8} \,,
\end{equation}
we obtain the exact result
\begin{equation} \label{eq:ratio}
	r(\omega)=\frac{\pi}{H}+\frac{1}{\omega}\log \abs{\frac{{}_2\widetilde{F}_1(a_-,a_+;c_-;1/2)} {{}_2\widetilde{F}_1(a_-,a_+;c_+;1/2)}}^2 \,,
\end{equation}
where ${}_2\widetilde{F}_1(a,b;c;z)\equiv{}_2F_1(a,b;c;z)/\Gamma(c)$ is the regularized hypergeometric function. Then, at fixed $d$ and $\nu$, $H \, r(\omega)$ depends only on $\omega/H$ and $\gamma$, as illustrated in Fig.~\ref{fig:rvsomega}. The pure quartic case $c_s=0$ gives $r=\pi/H$, while the quadratic case $\alpha=0$ gives $r=2\pi/H$; when both operators are present, $r(\omega)$ is generally frequency-dependent, see \cite{Busch:2012ne}.

In terms of the physical momentum $p=k/a(t)$, the preferred-frame dispersion relation is
\begin{equation}
\omega^2(p)=m^2+c_s^2p^2+\frac{4\alpha^2}{H^2}p^4 \,.
\end{equation}
The quadratic and quartic gradient terms are equal at $p_*=c_sH/(2\alpha)$ and dominate below and above this scale, respectively. If the mass is negligible at the crossover, $\omega(p_*)/H\simeq\gamma/\sqrt{2}$. Thus, $\gamma$ sets the characteristic frequency scale for the change in the detector response.

When this scale lies well above $H$, an approximately standard de Sitter regime, with $Hr(\omega)\simeq2\pi$, can develop at detector gaps below the crossover. This behavior is visible for the larger values of $\gamma$ in Fig.~\ref{fig:rvsomega}; for smaller $\gamma$, no such plateau is resolved. At sufficiently large gaps, the quartic term dominates, giving the asymptotic value $H \, r(\omega)\to\pi$ associated with pure ghost inflation. Across the crossover, $r(\omega)$ is generically frequency dependent, so the mixed model does not satisfy the KMS relation at any single temperature.

The obstruction to thermality at $T_{\rm dS}$ is the failure of analyticity throughout the required thermal strip \cite{Busch:2012ne}. The asymptotic limits of the frequency-space correlator are
\begin{equation} \label{eq:mixedUVasymptotics}
		\widetilde G_-(\omega) \underset{\omega\to+\infty}{\sim} \mathcal C \left(\frac{\omega}{H}\right)^{(d-5)/2} \quad {\rm and} \quad 
		\widetilde G_-(\omega) \underset{\omega\to-\infty}{\sim} \mathcal C \, e^{\pi\omega/H-\pi\gamma/4}
		\left(\frac{-\omega}{H}\right)^{(d-5)/2} \,,
\end{equation}
with the same positive coefficient $\mathcal C$ in both limits. Since $G_-(z)=\int_{\mathbb R}\frac{\dd\omega}{\sqrt{2\pi}}\,e^{-i\omega z}\widetilde G_-(\omega)$, the open strip in which the integral converges absolutely is $0>\Im z>-\pi/H$. Thus, as in the pure ghost case, a singularity at $z=-i\pi/H$ lies halfway across the analytic strip required for a Wightman function in equilibrium at $T_{\rm dS}$. Unlike the pure quartic case, however, the negative-frequency asymptotics contain the additional factor $e^{-\pi\gamma/4}$, which prevents the frequency-space KMS relation $\widetilde G_-(\omega)=e^{\beta\omega}\widetilde G_-(-\omega)$ from holding even at $\beta=\pi/H$.\footnote{This factor contributes $\pi\gamma/(4\omega)$ to $r(\omega)$ at large positive $\omega$. Its contribution therefore vanishes asymptotically, leaving $H \,r(\omega)\to\pi$; see Fig.~\ref{fig:rvsomega}.} 

The frequency dependence of $r(\omega)$ shows that, in general, inflation is not thermal. This also calls into question the interpretation of the de Sitter entropy $S_{\rm dS}=\pi/(GH^2)$. It was proposed in \cite{Arkani-Hamed:2007ryv,Dubovsky:2008rf,Dubovsky:2011uy} that one way to interpret the de Sitter entropy is as an upper bound on the number of e-folds of inflation $N$: the duration of inflation determines how much information a late-time observer can extract about the early phase from the perturbations it produced. It was shown that the bound $S_{\rm dS} \gtrsim N$ holds in general, in the absence of eternal inflation and assuming the Null Energy Condition. It is unclear, however, how this bound should be interpreted once the connection with thermality is lost.

Although the exact mixed theory violates KMS, the two-point function computed perturbatively about the $\alpha=0$ Bunch--Davies vacuum satisfies KMS at $T_{\rm dS}$ order by order in $\alpha^2$, at fixed $c_s>0$. We can solve Eq.~(\ref{eq:mixedEOM}) iteratively and verify that the resulting modes satisfy the sufficient conditions for KMS at each order (see footnote~\ref{foot: sufficient condition}), yielding a correlator analytic throughout $0>\Im z>-\beta_{\rm dS}$. The exact modes, however, have leading ultraviolet phase $e^{i\alpha(k/(aH))^2}$, since the quartic term dominates at sufficiently large momentum for every $\alpha>0$. The expansion is thus nonuniform in momentum, and the exact KMS violation involves contributions beyond every power of $\alpha$, as illustrated by the factor $e^{-\pi\gamma/4}=e^{-\pi c_s^2/(4\alpha)}$ in Eq.~(\ref{eq:mixedUVasymptotics}). This perturbative preservation of KMS is not general. In App.~\ref{app: 3-point}, we show that interactions which preserve scale invariance but break de Sitter invariance through the preferred foliation can violate KMS already in the leading connected three-point function.

\subsection{Euclidean quantization} \label{sec: Euc quantization}

The Euclidean continuation of the de Sitter metric is the sphere $S^d$, whose Euclidean time has period $2\pi/H$. In this section we check that, even in the presence of a preferred foliation, one can select the standard Bunch--Davies vacuum imposing regularity at the pole of the Euclidean sphere. As we saw above, the geometrical periodicity of the Euclidean continuation does not guarantee that KMS is preserved: singularities can appear in the analytic strip.

De Sitter spacetime in flat $(f)$ and global $(g)$ coordinates is described by the background metrics
\begin{equation}
	\dd s_f^2=-\dd t^2+a_f^2(t)\dd\vb{x}^2 \,,\quad
	\dd s_g^2=-\dd T^2+a_g^2(T)\dd\Omega_{d-1}^2 \,,\quad
	a_f(t)=e^{Ht} \,,\quad a_g(T)=H^{-1}\cosh(HT) \,.
\end{equation}
As in the previous analysis, we work with fields canonically normalized with respect to proper time, $\varphi^f=a_f^{(d-1)/2}\phi^f$ and $\varphi^g=a_g^{(d-1)/2}\phi^g$. For the theories considered here, which contain foliation-dependent spatial operators, the mode equations are
\begin{align}
	&\ddot\varphi^f_k +\left[ H^2\nu^2 + \frac{c_s^2k^2}{a_f^2} + \frac{c_n^2H^{2-2n}k^{2n}}{a_f^{2n}} \right] \varphi^f_k=0 \,,\\
	&\ddot\varphi^g_l + \left[ H^2\nu^2 + \frac{c_s^2\lambda_l}{a_g^2} + \frac{c_n^2H^{2-2n}\lambda_l^n}{a_g^{2n}} +\frac{(d-1)(d-3)}{4a_g^2} \right] \varphi^g_l=0 \,. \label{eq: eom g}
\end{align}
Here $\lambda_l=l(l+d-2)$ is the eigenvalue of the negative spatial Laplacian on the unit sphere $S^{d-1}$, and dots denote derivatives with respect to the corresponding proper time. We take $n\in\mathbb{N}$ with $n>1$ and $c_s,c_n\geq0$. The standard theory corresponds to $c_n=0$ and $c_s=1$, while the mixed model studied above has $n=2,c_2=2\alpha$. The expressions in square brackets define the squared mode frequencies $(\omega^f_k)^2$ and $(\omega^g_l)^2$, respectively. In either coordinate system, the modes satisfy the Wronskian condition $\varphi\dot\varphi^*-\dot\varphi\varphi^*=i$.

Notice that the two equations are derived from the same underlying action, but they are not simply related by a change of coordinates: in the two cases the constant-inflaton surfaces on the background are either flat Euclidean or spheres, respectively.\footnote{The term $(d-1)(d-3)/(4a_g^2)$ in Eq.~(\ref{eq: eom g}) arises from time derivatives of the scale factor introduced by the canonical rescaling $\varphi^g=a_g^{(d-1)/2}\phi^g$. The actions and equations of motion for the unrescaled fields $\phi^f$ and $\phi^g$ have the same form, with the scale factor and spatial Laplacian appropriate to each slicing.}  Let us focus on modes in global coordinates whose wavelengths are much shorter than the radius of the spatial sphere. We want to check that for these modes, the choice of vacuum in global coordinates, obtained by imposing regularity on the Euclidean sphere, gives the same prescription at late times as by selecting positive-frequency modes in flat coordinates.

In the ultraviolet regime, where the mode frequency is large and varies adiabatically ($|\dot\omega|/\omega^2\ll1$), the normalized positive-frequency solution takes the form $\varphi\sim e^{-i\int\omega\,\dd t}/\sqrt{2\omega}$. To connect this solution with the Euclidean vacuum prescription, we analytically continue global time according to
\begin{equation}
	T=\frac{i}{H}\left(\theta-\frac{\pi}{2}\right) \,,\quad
	\dd s_E^2=H^{-2}\left(\dd\theta^2+\sin^2\theta\,\dd\Omega_{d-1}^2\right) \,,\quad
	0<\theta\leq\frac{\pi}{2} \,.
\end{equation}
Along this contour, $a_g=H^{-1}\sin\theta$, and the positive-frequency exponent becomes $H^{-1}\int^\theta\omega^g_l(\theta')\,\dd\theta'$. For $c_n>0$ and $l>0$, the frequency behaves near the pole as $\omega^g_l\sim Hc_n\lambda_l^{n/2}\theta^{-n}$. Integrating this leading term gives
\begin{equation}
	\log|\varphi^g_l| \underset{\theta\to 0}{\sim} -\frac{c_n\lambda_l^{n/2}}{(n-1)\theta^{n-1}} \,.
\end{equation}
The exponential damping also makes the original field $\phi^g_l = a_g^{-(d-1)/2} \varphi^g_l$ regular at the pole, whereas the opposite-frequency solution grows exponentially and is singular. Euclidean regularity therefore selects the positive-frequency ultraviolet solution.

At late times $T \to \infty$, to recover a planar mode with comoving momentum $k$, we take $l\to\infty$ at fixed $t,k$, with
\begin{equation} \label{eq: T and t}
	T = t+\frac1H\log\frac{2H\sqrt{\lambda_l}}{k} \,.
\end{equation}
The physical momenta then agree in this limit,
\begin{equation}
	\frac{\lambda_l}{a_g^2(T)} = \frac{k^2}{a_f^2(t)} \left[ 1 + \frac{k^2}{4H^2\lambda_l a_f^2(t)} \right]^{-2}	\xrightarrow{l \to \infty} \frac{k^2}{a_f^2(t)} \,.
\end{equation}
Since $\dd T=\dd t$, the global mode equation tends to the planar one with the same Wronskian normalization.

\section{Conclusions}
\label{sec: Discussion}

The analysis above shows that de Sitter thermality is generically lost in an inflationary model. Even when we neglect deviations of the metric from de Sitter and we have exact scale invariance, i.e.~time-translation invariance for a comoving observer, the presence of a preferred slicing induces a breaking of thermality: the KMS property is not preserved.

The loss of thermality is problematic if one wants to see inflation as an operative way to probe de Sitter and its entropy, as suggested in \cite{Arkani-Hamed:2007ryv}. It remains open whether the departure from thermality affects the bounds studied in \cite{Arkani-Hamed:2007ryv}. Recent work, see \cite{Harlow:2026pwe, Chen:2026boh, Cui:2026bcd, Milekhin:2026tbi} and references therein, also finds problems in the thermal interpretation of pure de Sitter when one considers the gravitational backreaction or the presence of physical observers. In general, the thermodynamic interpretation of horizons in a cosmological setting seems way more challenging than in the case of black holes.

\appendix

\mysection{Acknowledgments}

{\small
    We would like to thank F.~Cesi, L.~Di Pietro, A.~Fumagalli, M.~Laine, M.~Mirbabayi and L.~Senatore for helpful discussions.

	The authors used ChatGPT (OpenAI) as an assistive tool for discussing aspects of the mathematical results, editing the text, and producing the figures. All AI-assisted suggestions were critically assessed: the authors take full responsibility for the final content.
    
    PC and JGE are funded by the European Union via the AdG ERC Project ``BestLobe" (Grant Agreement n.~101264087).  Views and opinions expressed are however those of the author(s) only and do not necessarily reflect those of the European Union or the European Research Council. Neither the European Union nor the granting authority can be held responsible for them.
    
    FR is supported by the research grant number 20227S3M3B “Bubble Dynamics in Cosmological Phase Transitions” under the program PRIN 2022 of the Italian Ministero dell’Università e della Ricerca (MUR), by the FIS3 project DAWN -- “Charting the Path to Cosmic Dawn through the Footprints of the First Stars and Black Holes” (Project No. FIS-2024-01621), and by Sapienza University of Rome through the Avvio alla Ricerca 2025 grant, project ACQUE -- “Aspetti della Cosmologia Quantistica dell’Universo in Espansione” (Project No. SAP\_RICERCA\_2025\_ACQUE\_RICCAR\_F\_01).
}

\section{KMS condition for an interacting three-point function} \label{app: 3-point}

In this appendix we study KMS in the three-point function and show that, for interactions associated with the preferred inflaton foliation, KMS is perturbatively violated.

Let $W_{abc}(z_1,z_2,z_3) \equiv \expval{\phi(z_a,\mathbf{x}) \phi(z_b,\mathbf{x}) \phi(z_c,\mathbf{x})}$ denote the three-point Wightman function at a common spatial position, where $(a,b,c)$ is a permutation of $(1,2,3)$ specifying the operator ordering. For a Gibbs density matrix $\rho=e^{-\beta H}/Z$, with $Z=\tr e^{-\beta H}$, the spectral representation reads
\begin{equation} \label{eq: 3-point spectral}
	W_{123}(z_1,z_2,z_3)=\dfrac{1}{Z}\sum_{m,n,\ell}\phi_{mn}\phi_{n\ell}\phi_{\ell m}
	e^{-[\beta+i(z_3-z_1)]E_m+i(z_2-z_1)E_n+i(z_3-z_2)E_\ell}\,,
\end{equation}
where $\phi_{mn}=\bra{E_m}\phi(0,\mathbf{x})\ket{E_n}$. Suppression at large energies ensures analyticity when the three intervals $\beta-\Im(z_3-z_1)$, $\Im(z_2-z_1)$ and $\Im(z_3-z_2)$ are positive,
\begin{equation} \label{eq: 3-point anal}
	\Im z_3>\Im z_2>\Im z_1>\Im z_3-\beta\,.
\end{equation}
Using $e^{-\beta H}\phi(z_1,\mathbf{x})=\phi(z_1+i\beta,\mathbf{x})e^{-\beta H}$ and cyclicity of the trace, we obtain
\begin{equation} \label{eq: KMS 3point}
	W_{123}(z_1,z_2,z_3)=W_{231}(z_1+i\beta,z_2,z_3)\,.
\end{equation}
Both correlators lie within their respective analytic domains since Eq.~(\ref{eq: 3-point anal}) also implies $\Im(z_1+i\beta)>\Im z_3>\Im z_2>\Im z_1$.

\subsection{$\lambda \, \phi^3$}

We choose a conformally coupled scalar in $d=4$ ($\nu=i/2$) and first consider the de Sitter-invariant interaction $S_{\rm int}=-\int\dd^4x\,\sqrt{-g}\,\lambda\phi^3/3!$. For real cosmic times $t_i$, define $\tau_i=-e^{-Ht_i}/H$. Let $F(\tau,\tau')=T\exp[-i\int_{\tau'}^\tau\dd s\,H_I(s)]$, with $H_I$ the conformal-time interaction Hamiltonian (in the interaction picture) and $T$ ordering along the oriented integration path. The Wightman boundary value can be written in the in-in formalism as
\begin{equation} \label{eq: 3-point in-in}
W_{abc}(t_1,t_2,t_3)=\expval{F(-\infty_+,\tau_a)\,\phi^{\rm I}(\tau_a,\mathbf{x})\,F(\tau_a,\tau_b)\,\phi^{\rm I}(\tau_b,\mathbf{x})\,F(\tau_b,\tau_c)\,\phi^{\rm I}(\tau_c,\mathbf{x})\,F(\tau_c,-\infty_-)}_0\,,
\end{equation}
where $\phi^{\rm I}$ is the interaction-picture field and $\expval{\cdots}_0$ denotes the free Bunch--Davies expectation value, with vacuum bubbles removed, and $-\infty_\pm\equiv-\infty(1\pm i\epsilon)$ implement the vacuum prescription. The complex-time correlator $W_{abc}(z_1,z_2,z_3)$ is obtained by analytic continuation of these boundary values.

In the following calculation, we retain only connected contributions. Expanding Eq.~(\ref{eq: 3-point in-in}) to first order in $\lambda$, we obtain
\begin{align} \label{eq: 3-point in-in 2}
W_{abc}(t_1,t_2,t_3)=&\int_{-\infty_+}^{\tau_a}\dd\tau'\,K_{---}(\tau')-\int_{\tau_b}^{\tau_a}\dd\tau'\,K_{+--}(\tau')\nonumber\\
&-\int_{\tau_c}^{\tau_b}\dd\tau'\,K_{++-}(\tau')-\int_{-\infty_-}^{\tau_c}\dd\tau'\,K_{+++}(\tau')+\mathcal{O}(\lambda^2)\,.
\end{align}
Let $x'=(\tau',\mathbf{x}')$ denote the interaction vertex and $x_j=(\tau_j,\mathbf{x})$ the external insertions, with $\phi_j^{\rm I}\equiv\phi^{\rm I}(x_j)$. For instance,
\begin{align} \label{eq: 3-point K example}
K_{---}(\tau')&=i\expval{H_I(\tau')\phi_a^{\rm I}\phi_b^{\rm I}\phi_c^{\rm I}}_0=\frac{i\lambda a^4(\tau')}{3!}\int_{\mathbb{R}^3}\dd^3\mathbf{x}'\,\expval{(\phi^{\rm I}(x'))^3\phi_a^{\rm I}\phi_b^{\rm I}\phi_c^{\rm I}}_0\nonumber\\
&=i\lambda a^4(\tau')\int_{\mathbb{R}^3}\dd^3\mathbf{x}'\,G_-(x',x_a)G_-(x',x_b)G_-(x',x_c)\,.
\end{align}
For a conformally coupled scalar in four dimensions,
\begin{equation} \label{eq: 3-point Wightman}
G_{\sigma_j}(x',x_j)=\frac{H^2\tau'\tau_j}{4\pi^2}\frac{1}{\abs{\mathbf{x}'-\mathbf{x}}^2-(\tau'-\tau_j+i\epsilon\sigma_j)^2}\,,\quad \sigma_j=\pm1\,,
\end{equation}
with $G_-(x',x_j)=\expval{\phi^{\rm I}(x')\phi^{\rm I}(x_j)}_0$ and $G_+(x',x_j)=\expval{\phi^{\rm I}(x_j)\phi^{\rm I}(x')}_0$. The three signs in $K_{\sigma_a\sigma_b\sigma_c}$ specify the operator ordering in the two-point functions associated with the external fields labeled $a$, $b$, and $c$, respectively.

To perform the spatial integral, we shift $\mathbf{x}'\to\mathbf{x}'+\mathbf{x}$, so that the spatial dependence of the integrand is only through $r\equiv\abs{\mathbf{x}'}$. By parity, we can extend the radial integral to the entire real line and close the contour in the upper half-plane. Evaluating the residues at $r=\sigma_j(\tau'-\tau_j)+i\epsilon$, we obtain a product over the ordered pairs $(j,k)\in\mathcal{P}_{abc}\equiv\{(a,b),(a,c),(b,c)\}$,
\begin{align} \label{eq: 3-point P def}
K_{\sigma_a\sigma_b\sigma_c}(\tau') &=\frac{\lambda H^2\tau_1\tau_2\tau_3}{32\pi^4\tau'} \, Q_{\sigma_a\sigma_b\sigma_c}(\tau') \quad {\rm with} \\
Q_{\sigma_a\sigma_b\sigma_c}(\tau') & \equiv\prod_{(j,k)\in\mathcal{P}_{abc}}\frac{1}{\sigma_j(\tau'-\tau_j)+\sigma_k(\tau'-\tau_k)+2i\epsilon}\,. \label{eq: 3-point P def Q}
\end{align}

The two past integrals in Eq.~(\ref{eq: 3-point in-in 2}) converge because $K_{\pm\pm\pm}(\tau')=\mathcal{O}(\tau'^{-4})$ as $\tau'\to-\infty$. After the spatial integration, their contours can be deformed to the negative real axis without crossing poles, retaining the $i\epsilon$ prescription in $K_{\sigma_a\sigma_b\sigma_c}$. Define $b_{jk}=(\tau_j+\tau_k)/2$. For each pair $(j,k)\in\mathcal{P}_{abc}$, let $i$ denote the remaining label. For distinct external times, Eq.~(\ref{eq: 3-point P def}) gives
\begin{align}
K_{\pm\pm\pm}(\tau')&=\pm\frac{\lambda H^2\tau_1\tau_2\tau_3}{64\pi^4\tau'}\sum_{(j,k)\in\mathcal{P}_{abc}}\frac{1}{(\tau_i-\tau_j)(\tau_i-\tau_k)(\tau'-b_{jk}\pm i\epsilon)}\,,\\
K_{+--}(\tau')&=-\frac{\lambda H^2\tau_1\tau_2\tau_3}{64\pi^4\tau'}\frac{1}{(\tau_a-\tau_b-2i\epsilon)(\tau_a-\tau_c-2i\epsilon)(\tau'-b_{bc}-i\epsilon)}\,, \\
K_{++-}(\tau')&=\frac{\lambda H^2\tau_1\tau_2\tau_3}{64\pi^4\tau'}\frac{1}{(\tau_a-\tau_c-2i\epsilon)(\tau_b-\tau_c-2i\epsilon)(\tau'-b_{ab}+i\epsilon)}\,.
\end{align} 
We express the primitive in terms of the principal logarithm, with its cut along the negative real axis, as
\begin{equation} \label{eq: 3-point primitive}
\int\frac{\dd\tau'}{\tau'(\tau'-b_{jk}+i\sigma\epsilon)}=\frac{1}{b_{jk}-i\sigma\epsilon}\log\!\left(1-\frac{b_{jk}-i\sigma\epsilon}{\tau'}\right)\,,\quad \sigma=\pm1\,,
\end{equation}
which vanishes as $\tau'\to-\infty$. Along the deformed integration paths, $\tau'<0$, so the imaginary part of $1-(b_{jk}-i\sigma\epsilon)/\tau'$ has a fixed, nonzero sign for $\epsilon>0$. Consequently, the argument of the logarithm never crosses its branch cut. For generic separated external times, we may take $\epsilon\to0^+$ in the $\tau'$-independent coefficients after integration. The contributions at $\tau_c$ associated with the pole $b_{ab}$ and at $\tau_a$ associated with $b_{bc}$ cancel between terms of Eq.~(\ref{eq: 3-point in-in 2}). Evaluating the remaining endpoints gives
\begin{equation} \label{eq: 3-point conformal}
W_{abc}(t_1,t_2,t_3)=-\frac{\lambda H^2\tau_1\tau_2\tau_3}{64\pi^4}\lim_{\epsilon\to0^+}\sum_{(j,k)\in\mathcal{P}_{abc}}\frac{\log\!\left[-\dfrac{(\tau_j-\tau_k-2i\epsilon)^2}{4\tau_j\tau_k}\right]}{b_{jk}(\tau_i-\tau_j)(\tau_i-\tau_k)}+\mathcal{O}(\lambda^2)\,.
\end{equation}
Here we have combined $\log[1-(b_{jk}+i\epsilon)/\tau_j]$ and $\log[1-(b_{jk}-i\epsilon)/\tau_k]$. Their arguments lie in opposite half-planes, and the sum of their principal phases lies in $(-\pi,\pi)$, so the two logarithms combine into the principal logarithm of their product.

We now continue to complex cosmic times, $\tau_j=-e^{-Hz_j}/H$, and define $u_{jk}\equiv H(z_j-z_k)/2$, so that
\begin{equation} \label{eq: 3-point cosmic log argument}
\frac{(\tau_j-\tau_k)^2}{4\tau_j\tau_k}=\sinh^2 u_{jk}\,.
\end{equation}
For each $(j,k)\in\mathcal{P}_{abc}$, the prescription in Eq.~(\ref{eq: 3-point conformal}) selects $\Im u_{jk}\to0^-$, approaching the logarithmic cut from above for $\Re u_{jk}>0$ and from below for $\Re u_{jk}<0$. At fixed nonzero $\Re u_{jk}$, the argument $-\sinh^2 u_{jk}$ traces an ellipse as $\Im u_{jk}$ decreases from $0$ to $-\pi$, crossing the positive real axis at $\Im u_{jk}=-\pi/2$ and reaching the logarithmic cut again at $\Im u_{jk}=-\pi$. For $\Re u_{jk}=0$, the argument $-\sinh^2 u_{jk}$ is positive throughout the open strip. All logarithms are therefore analytic when $-\pi<\Im u_{jk}<0$ for every $(j,k)\in\mathcal{P}_{abc}$. These inequalities reproduce the KMS analyticity domain, given for $W_{123}$ in Eq.~(\ref{eq: 3-point anal}) at $\beta=\beta_{\rm dS}$. The continued correlator reads
\begin{equation} \label{eq: KMS 3-point sol}
W_{abc}(z_1,z_2,z_3)=-\frac{\lambda H^2}{256\pi^4}\sum_{(j,k)\in\mathcal{P}_{abc}}\frac{\log[-\sinh^2 u_{jk}]}{\cosh u_{jk}\,\sinh u_{ji}\,\sinh u_{ki}}+\mathcal{O}(\lambda^2)\,.
\end{equation}
The apparent poles at the zeros of $\cosh u_{jk}$ are removable, since $\log(1-\cosh^2 u_{jk})$ vanishes quadratically there, while the other denominators do not vanish in the open domain. The leading connected three-point function in Eq.~(\ref{eq: KMS 3-point sol}) satisfies the KMS condition in Eq.~(\ref{eq: KMS 3point}) at $\beta=\beta_{\rm dS}$.

\subsection{$\lambda \, \phi^2 \nabla^2\phi$}

The exact two-point function of the mixed-dispersion model in Sec.~\ref{sec: KMS inflation} exhibits a nonperturbative violation of KMS: treating the quartic spatial-derivative term perturbatively preserves KMS at $T_{\rm dS}$. To test whether a spatial-derivative interaction can violate KMS at finite order, we consider the cubic vertex $S_{\rm int} = - \int \dd^4x \, \sqrt{-g} \, \lambda \phi^2 a^{-2} \nabla^2 \phi / 3!$, which preserves dilations and breaks de Sitter invariance. Reusing the kernels of the $\lambda\phi^3$ calculation, we find that the connected three-point function violates KMS at $T_{\rm dS}$ already at first order in $\lambda$.

The flat-space wave equation for the conformally rescaled field implies that the Wightman functions in Eq.~(\ref{eq: 3-point Wightman}) satisfy
\begin{equation}
\nabla_{\mathbf{x}'}^2G_{\sigma_\ell}(x',x_\ell)=\tau_\ell\partial_{\tau_\ell}^2\!\left[\frac{G_{\sigma_\ell}(x',x_\ell)}{\tau_\ell}\right]\,,\quad \ell=1,2,3\,.
\end{equation}
The factor $a^{-2}(\tau')=(H \tau')^2$ replaces $\lambda H^2/\tau'$ in Eq.~(\ref{eq: 3-point P def}) by $\lambda H^4\tau'$. Averaging over the three choices of differentiated leg amounts to applying $\mathcal{D}\equiv\frac{1}{3}\sum_{\ell=1}^{3}\partial_{\tau_\ell}^2$ to the product $Q_{\sigma_a\sigma_b\sigma_c}(\tau')$ in that equation, with the prefactor $\tau_1\tau_2\tau_3$ kept outside the derivatives.

The time integrals can now be evaluated using the primitive\footnote{We use $\int_{\tau_m}^{\tau_n}\dd\tau'\,\mathcal{D}f(\tau')=\mathcal{D}\int_{\tau_m}^{\tau_n}\dd\tau'\,f(\tau')-\frac{1}{3}\left[(\partial_{\tau'}+2\partial_{\tau_n})f(\tau')\right]_{\tau'=\tau_n}+\frac{1}{3}\left[(\partial_{\tau'}+2\partial_{\tau_m})f(\tau')\right]_{\tau'=\tau_m}$. The external-time derivatives are taken at fixed $\tau'$ before evaluating the endpoints.}
\begin{equation} \label{eq: 3-point primitive 2}
\int\dd\tau'\,\frac{\tau'}{\tau'-b_{jk}+i\sigma\epsilon}=\tau'+(b_{jk}-i\sigma\epsilon)\left[\log\!\left(1-\frac{b_{jk}-i\sigma\epsilon}{\tau'}\right)+\log(-H\tau')\right]\,,\quad \sigma=\pm1\,.
\end{equation}
The past contributions cancel upon summing over poles, owing to the $\tau'^{-3}$ falloff of the products with equal signs. Evaluating $\log(-H\tau')$ at the remaining integration limits gives $\log(-H\tau_j)+\log(-H\tau_k)=-H(t_j+t_k)$, whose unique analytic continuation is $-H(z_j+z_k)$. Proceeding as for the de Sitter-invariant interaction, we obtain
\begin{align} \label{eq: 3-point laplacian}
W_{abc}(z_1,z_2,z_3)=&-\frac{\lambda H^4\tau_1\tau_2\tau_3}{64\pi^4}\sum_{(j,k)\in\mathcal{P}_{abc}}\bigl(\log[-\sinh^2 u_{jk}]+Hz_i\bigr)\mathcal{D}\!\left[\frac{b_{jk}}{(\tau_i-\tau_j)(\tau_i-\tau_k)}\right]\nonumber\\
&+\text{rational terms}+\mathcal{O}(\lambda^2)\,,
\end{align}
where we substitute $\tau_\ell=-e^{-Hz_\ell}/H$ after differentiation. The rational (non-logarithmic) terms can be expressed in terms of hyperbolic sines and cosines of $u_{jk}$. They are regular throughout the corresponding KMS analyticity domain, given for $W_{123}$ in Eq.~(\ref{eq: 3-point anal}) at $\beta=\beta_{\rm dS}$, where the logarithms are also analytic, as in the de Sitter-invariant case. These terms are independent of the operator ordering and are single-valued functions of the conformal times. Since the shift $z_1\to z_1+i\beta_{\rm dS}$ leaves all $\tau_\ell$ unchanged, they are invariant under the cyclic KMS transformation. The only change comes from the term $Hz_1$ associated with the pair $(2,3)$, which increases by $2\pi i$. Thus
\begin{equation} \label{eq: 3-point KMS defect}
W_{123}(z_1,z_2,z_3)-W_{231}(z_1+i\beta_{\rm dS},z_2,z_3)=\frac{i\lambda H^4\tau_1\tau_2\tau_3}{32\pi^3}\mathcal{D}\!\left[\frac{b_{23}}{(\tau_1-\tau_2)(\tau_1-\tau_3)}\right]+\mathcal{O}(\lambda^2)\,.
\end{equation}
For example, at $(z_1,z_2,z_3)=(-i\beta_{\rm dS}/4,0,i\beta_{\rm dS}/2)$, the difference is $i\lambda H^4/(192\pi^3)+\mathcal{O}(\lambda^2)$. The stationary correlator therefore violates KMS at $T_{\rm dS}$ already at first order in $\lambda$.

\subsection{$\lambda \, \dot\phi^3$}

A constant $c_s<1$ also preserves the quadratic KMS relation exactly, since a spatial rescaling gives Eq.~(\ref{eq:cscorrelator}). In the EFT of inflation, the operator that reduces $c_s$ also generates cubic and quartic interactions tied to the preferred foliation, including a contribution to $\dot\phi^3$. We test the corresponding interaction for the conformally coupled scalar, $S_{\rm int}= -\int\dd^4x\, \sqrt{-g}\, \lambda\dot\phi^3 /3! $.\footnote{The interaction that is fixed in terms of $c_s$ is actually $\dot\phi(\nabla\phi)^2$ \cite{Cheung:2007st}. Since our goal is to show that the breaking of KMS is generic, we here focus on the simpler interaction $\dot\phi^3$. The Legendre transform gives $H_I(\tau')=\frac{\lambda}{3!}\int\dd^3\mathbf{x}'\,a(\tau') 	(\partial_{\tau'}\phi^{\rm I})^3$ at first order in $\lambda$. It also generates the quartic term which is beyond the order considered here.}

As in the $\lambda\phi^3$ calculation, the kernel involves a spatial integral over three $G_{\sigma_i} (x',x_i)$, now with a time derivative acting on each propagator at the vertex.\footnote{For constant $c_s>0$, the spatial rescaling $\mathbf{x}=c_s\mathbf{y}$ gives the propagator in Eq.~(\ref{eq: 3-point Wightman}) multiplied by $c_s^{-3}$. The three propagators and the spatial integration measure give an overall factor of $c_s^{-6}$ in the leading connected three-point function at fixed $\lambda$. This factor multiplies both sides of the cyclic KMS relation, so we use the $c_s=1$ propagator for simplicity.} To reuse the earlier integral, we give each propagator in Eq.~(\ref{eq: 3-point Wightman}) its own vertex time $s_\ell$. We can then integrate over space before differentiating, with $\tau'-\tau_\ell$ replaced by $s_\ell-\tau_\ell$ in
Eq.~(\ref{eq: 3-point P def Q}). The derivatives act on $s_a s_b s_c \, Q_{\sigma_a\sigma_b\sigma_c}$, where the factors $s_\ell$ come from the propagator numerators. Each $\partial_{s_\ell}$ either differentiates its numerator factor $s_\ell$ or acts on $Q_{\sigma_a\sigma_b\sigma_c}$ as $-\partial_{\tau_\ell}$. Expanding the three derivatives and then setting $s_a=s_b=s_c=\tau'$ gives
\begin{equation} \label{eq: 3-point temporal kernel}
	K_{\sigma_a\sigma_b\sigma_c}(\tau')=
	\frac{\lambda H^5\tau_1\tau_2\tau_3}{32\pi^4}
	\sum_{n=0}^3(-\tau')^{n-1}
	\mathcal E_n Q_{\sigma_a\sigma_b\sigma_c}(\tau') \,,
\end{equation}
where $\mathcal E_n$ sums all products of $n$ distinct external-time derivatives and acts only on $Q_{\sigma_a\sigma_b\sigma_c}$,
\begin{align}
	\mathcal E_0 = 1 \,, \quad \mathcal E_1 =
	\partial_{\tau_a}+\partial_{\tau_b}+\partial_{\tau_c} \,, \quad
	\mathcal E_2 = 	\partial_{\tau_a}\partial_{\tau_b}
	+\partial_{\tau_a}\partial_{\tau_c}
	+\partial_{\tau_b}\partial_{\tau_c} \,, \quad \mathcal E_3 =
	\partial_{\tau_a}\partial_{\tau_b}\partial_{\tau_c} \,.
\end{align}

As in the $\lambda\phi^3$ calculation, we evaluate the time integrals on the principal branch, since the logarithm arguments avoid the cut along the integration paths. The result is 
\begin{align} \label{eq: 3-point temporal cubic}
	W_{abc}(z_1,z_2,z_3)
	={}&-\frac{\lambda H^5\tau_1\tau_2\tau_3}{64\pi^4}
	\Bigg\{
	\sum_{(j,k)\in\mathcal P_{abc}}
	\log[-\sinh^2 u_{jk}]
	\sum_{n=0}^3\mathcal E_n\!\left[
	\frac{(-b_{jk})^{n-1}}{(\tau_i-\tau_j)(\tau_i-\tau_k)}
	\right]\nonumber\\
	&\quad+\sum_{i=a,b,c}Hz_i
	\sum_{n=1}^3\mathcal E_n\!\left[
	\frac{(-b_{jk})^{n-1}}{(\tau_i-\tau_j)(\tau_i-\tau_k)}
	\right]\Bigg\}
	+\text{rational terms}+\mathcal O(\lambda^2)\,,
\end{align}
where in the second sum $(j,k)$ is the pair complementary to $i$.
We continue to complex cosmic times as above, setting $\tau_\ell=-e^{-Hz_\ell}/H$ after taking the derivatives. The term linear in $z_i$ comes from evaluating $\log(-H\tau')$ in the primitives with $n\geq1$. 

The correlator is analytic in the same KMS domain as before. In cosmic time, the rational terms are combinations of hyperbolic functions of $u_{jk}$ that are regular in this domain. They satisfy the cyclic relation separately because they are permutation symmetric and the shift leaves all $\tau_\ell$ unchanged. The contribution proportional to $\log[-\sinh^2 u_{jk}]$ is also invariant under the cyclic shift in Eq.~(\ref{eq: KMS 3point}), so the KMS violation comes entirely from
the change $Hz_1\to Hz_1+2\pi i$. The result is
\begin{align} \label{eq: 3-point temporal KMS defect}
	W_{123}(z_1,z_2,z_3)
	-W_{231}(z_1+i\beta_{\rm dS},z_2,z_3)=\frac{i\lambda H^5\tau_1\tau_2\tau_3}{32\pi^3}
	\sum_{n=1}^3\mathcal E_n\!\left[
	\frac{(-b_{23})^{n-1}}{(\tau_1-\tau_2)(\tau_1-\tau_3)}
	\right]+\mathcal O(\lambda^2)\,.
\end{align}
The $\lambda\dot\phi^3$ interaction therefore spoils KMS at $T_{\rm dS}$ already at first order in $\lambda$ for constant $c_s<1$.

\footnotesize
\bibliography{ref}

\end{document}